\documentclass[letterpaper]{article}
\PassOptionsToPackage{table}{xcolor}
\usepackage{preprint}
\usepackage[hyphens]{url}
\usepackage{graphicx,natbib,caption}
\usepackage{algorithm,algorithmic,listings}
\usepackage{amsmath,amssymb,booktabs,multirow,tcolorbox}
\usepackage[hidelinks,hyperfootnotes=false]{hyperref}
\DeclareCaptionStyle{ruled}{labelfont=normalfont,labelsep=colon,strut=off}

\title{ChunkingVDR: Bridging Page-Level and Token-Level Visual Document Retrieval with Structured Page Chunks}
\author{
    Zeliang Li\textsuperscript{\rm 1},
    Xiaofen Xing\textsuperscript{\rm 1}\corresponding,
    Kailing Guo\textsuperscript{\rm 1},
    JinChen Tang\textsuperscript{\rm 1},
    Xiangmin Xu\textsuperscript{\rm 2,1}
}
\affiliations{
    \textsuperscript{\rm 1}South China University of Technology\\
    \textsuperscript{\rm 2}Foshan University\\
    zeliang0li@163.com, xfxing@scut.edu.cn, guokl@scut.edu.cn,\\
    jchentang@163.com, xmxu@scut.edu.cn
}
\date{}
\hypersetup{
    pdftitle={ChunkingVDR: Bridging Page-Level and Token-Level Visual Document Retrieval with Structured Page Chunks},
    pdfauthor={Zeliang Li, Xiaofen Xing, Kailing Guo, JinChen Tang, Xiangmin Xu}
}

\begin{document}

\maketitle

\begin{abstract}
Visual Document Retrieval (VDR) builds retrieval systems by encoding page image into embedding with vision-language models. Existing methods face a fundamental trade-off. Token-level multi-vector models enable fine-grained evidence matching through late interaction, but require substantial storage and incur high retrieval latency. Page-level single-vector models are more efficient, but compress the entire page into a single global representation, causing local evidence to be overlooked. To address this issue, we propose \textbf{ChunkingVDR}, a chunk-level multi-vector VDR framework. It first constructs an axial chunk pyramid by partitioning pages along horizontal and vertical reading axes. A lightweight residual alignment adapter then calibrates query and chunk representations through multi-node contrastive learning. Finally, a two-route multi-scale retrieval algorithm aggregates query-relevant evidence across scales. Without costly token-level late interaction, ChunkingVDR enables local-evidence-aware retrieval. Experiments on the ViDoRe v3 benchmark show that ChunkingVDR consistently improves mainstream single-vector backbones, with average gains of $2.10$ and $3.09$ points under the $8$B and $2$B settings, respectively. ChunkingVDR-8B achieves $96\%$ of the retrieval performance of the best token-level multi-vector model while using only $1.99\%$ of its storage and $12.05\%$ of its latency, achieving a better balance between performance and efficiency.
\end{abstract}

\noindent\textbf{Code}\quad\url{https://github.com/zellee1998/ChunkingVDR.git}

\section{Introduction}
With the rapid development of vision-language models (VLMs) and multimodal embedding models \cite{shi2026urag}, document retrieval is shifting from the traditional OCR-centric paradigm toward a Visual Document Retrieval (VDR) of page-image-centric paradigm \cite{Tanaka_2025_CVPR}. Unlike text-based retrieval pipelines that rely on OCR and page element extraction \cite{wan2025mmgraphrag,guo2025rag}, VDR directly retrieves page images, reducing dependence on preprocessing quality and representing text, layout, tables, figures, and visual cues in a shared vision-language space \cite{Tanaka_2025_CVPR}. Existing page-image-centric VDR methods generally follow two routes: token-level retrieval based on multi-vector late interaction and page-level retrieval based on global page embeddings. Token-level methods such as ColPali \cite{faysse2025colpali} perform fine-grained matching between query tokens and page patches, showing strong local evidence localization on complex document pages. Subsequent models such as Nemotron-Colembed-VL \cite{moreira2026nemotron} achieve leading benchmark performance with stronger backbones, data pipelines, and training strategies. However, these methods require many token-level vectors per page and expensive multi-vector interactions, leading to substantial storage and latency overhead \cite{ma2025towards}.

A more deployment-efficient route is page-level single-vector VLM embedding \cite{yu2025visrag,ma2024unifying}. Representative methods such as VLM2Vec \cite{jiang2024vlm2vec} and Qwen3-VL-Embedding \cite{li2026qwen3} compress an entire page image into a single vector using the global representation ability of VLMs. This design greatly reduces index storage and query complexity, providing a practical foundation for large-scale VDR. However, compared with token-level late-interaction models, page-level single-vector methods still suffer from a clear evidence bottleneck: a single global page vector must encode the page topic, layout, local text, chart contents, and fine-grained evidence, so key local evidence can be diluted by overall page semantics \cite{xiao2025metaembed}. The limitation is therefore not only representation capacity, but also the lack of explicitly accessible intra-page evidence organization after global compression. Thus, balancing page-level retrieval efficiency with token-level evidence accessibility remains a key challenge in VDR.

\begin{figure}[t]
\centering
\includegraphics[width=0.98\columnwidth]{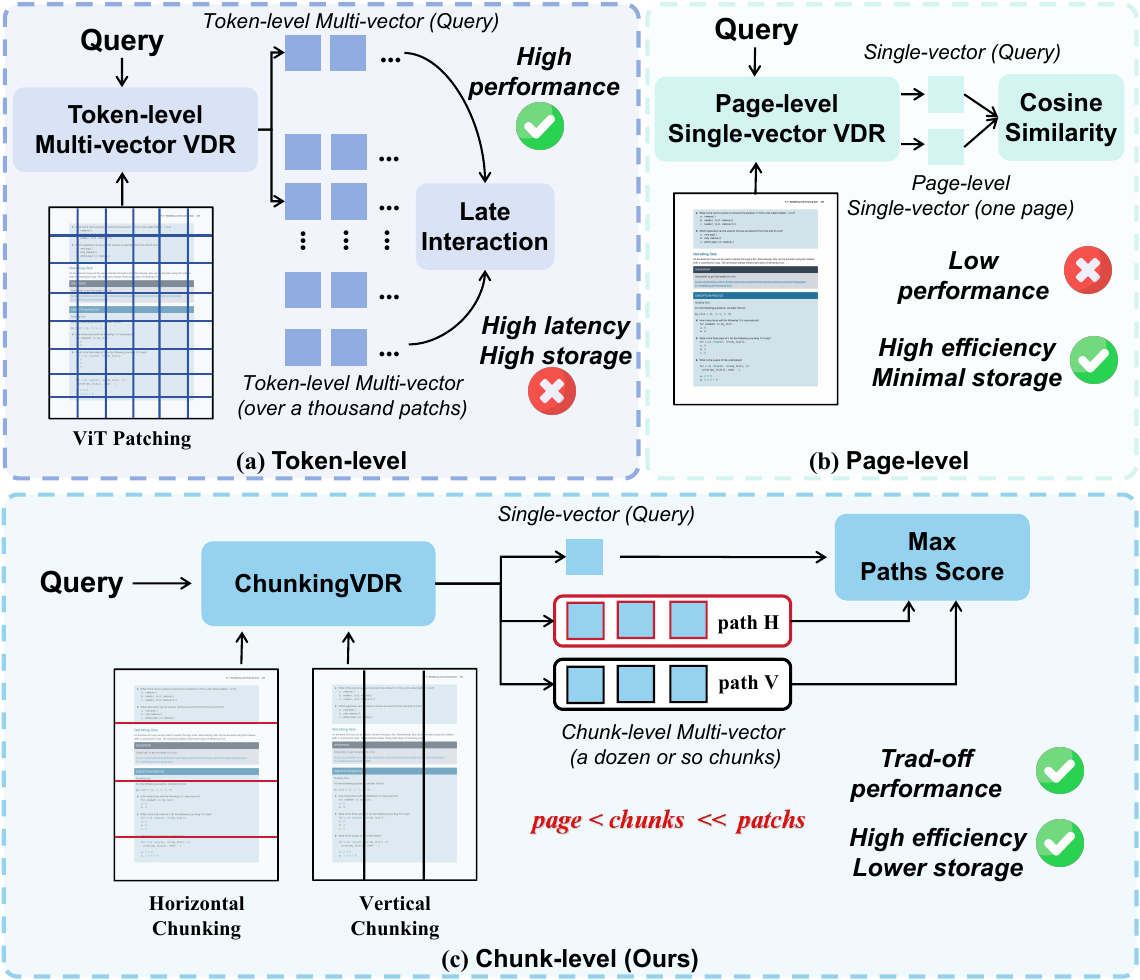}
\caption{Illustration of different VDR paradigms. (a) Token-level multi-vector late interaction provides strong local evidence matching but incurs high storage and latency costs. (b) Page-level single-vector similarity retrieval is efficient but weakens local evidence awareness. (c) Our chunk-level ChunkingVDR organizes and aggregates page chunks to balance local evidence modeling and deployment efficiency.}
\label{fig1}
\end{figure}

\begin{figure*}[t]
\centering
\includegraphics[width=0.96\textwidth]{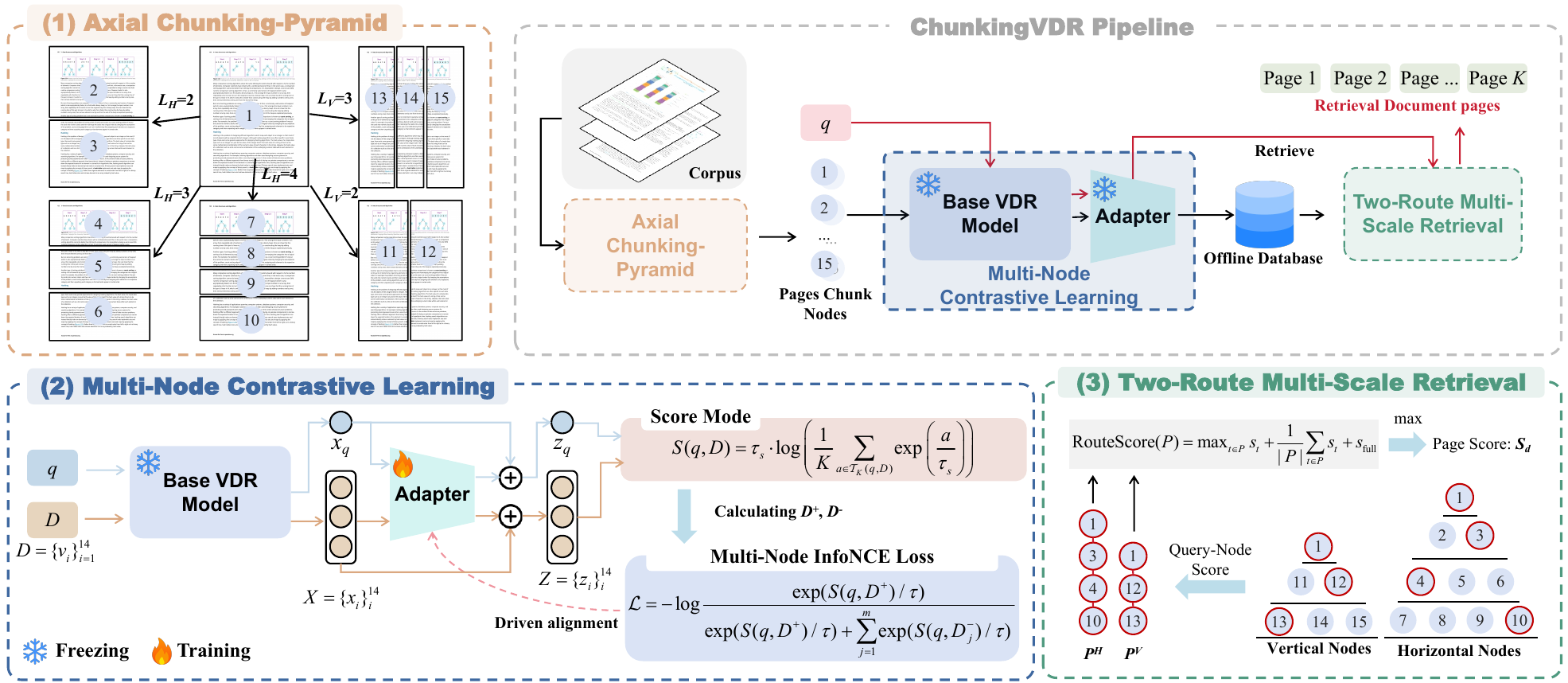}
\caption{Overview of ChunkingVDR. (1) The Axial Chunking-Pyramid partitions each page into a full-page node and multi-scale horizontal and vertical chunk nodes. (2) Multi-Node Contrastive Learning trains a lightweight Adapter to calibrate query-chunk representations while keeping the base model frozen. (3) Two-Route Multi-Scale Retrieval selects scale-ordered horizontal and vertical views and combines local evidence with the full-page score for retrieval.}
\label{fig2}
\end{figure*}

To address this challenge, we propose ChunkingVDR, a chunk-level VDR framework that exposes intra-page evidence through single-vector chunk-view embeddings. Rather than using one global page vector or dense token-level vectors, it represents the full page and axial chunks as page views. The Axial Chunking-Pyramid (ACP) first decomposes each page into multi-scale horizontal bands and vertical columns while preserving reading and layout continuity. A lightweight Residual Alignment Adapter then calibrates query and chunk-view representations while keeping the embedding backbone frozen. Using the adapted representations, Two-Route Multi-Scale Retrieval (TMR) selects query-relevant views along horizontal and vertical scales and combines local evidence with full-page context for ranking. This forms a coarse-grained multi-vector page representation with one vector per chunk, addressing the local-evidence bottleneck of page-level single-vector VDR without token-level late interaction. The main contributions are summarized as follows:

\begin{itemize}
    \item We propose ChunkingVDR, a chunk-level VDR framework distinct from token-level and page-level paradigms. To our knowledge, this work provides a novel perspective to lightweightly adapt a VDR backbone from the perspective of page chunks.

    \item We design an Axial Chunking-Pyramid and a lightweight Residual Alignment Adapter. ACP organizes multi-scale evidence along horizontal and vertical reading axes, while the Adapter calibrates query-chunk representations through multi-node contrastive learning.

    \item We introduce Two-Route Multi-Scale Retrieval that selects query-relevant views across scales and balances local evidence with full-page context for page-level relevance estimation.

    \item Experiments on the latest and challenging ViDoRe v3 show that ChunkingVDR outperforms page-level single-vector baselines and approaches token-level multi-vector models with much lower storage and latency costs.
\end{itemize}

\section{Related Work}

\paragraph{Token-level Multi-vector VDR}

ColBERT-style VDR methods follow a token-level multi-vector retrieval paradigm \cite{khattab2020colbert,faysse2025colpali}. They encode each page into visual patch vectors and each query into token vectors, computing relevance through late interaction such as $\mathrm{MaxSim}$ \cite{abdallah2026argus}. By explicitly matching query tokens with local regions, this paradigm provides fine-grained evidence localization across text, layout, tables, and figures \cite{tito2023hierarchical,van2023document,tanaka2023slidevqa}. ColPali introduced this paradigm into VLM-based document retrieval \cite{faysse2025colpali}, and subsequent models improve it through stronger alignment, training data, and backbones \cite{reddy2025video,moreira2026nemotron,huang2025beyond}. Region-enhanced retrievers such as RegionRAG/RegionRet also rely on multi-vector query-region interaction \cite{li2026regionrag,yan2026beyond}. Although these methods lead on benchmarks such as ViDoRe v3 \cite{loison2026vidore}, storing many patch vectors and performing query-time interactions incur high storage and latency costs \cite{zong2025towards}. Compression approaches \cite{yan2026visual} such as LightColPali \cite{ma2025towards} reduce this burden but retain costly interactions and degrade retrieval performance.

\paragraph{Page-level Single-vector VDR}

Page-level single-vector VDR compresses each page image into one global embedding, usually using the final-token representation of a VLM for retrieval \cite{zhang2024gme,chen2025mme5}. This paradigm greatly reduces index storage and query complexity, making it suitable for large-scale visual document retrieval. Early or general single-vector VLM retrievers, such as VLM2Vec and GME, are often optimized more for natural-image semantics and lack an explicit mechanism for attending to local evidence in information-rich document images \cite{jiang2024vlm2vec,zhang2024gme}. Recent universal multimodal embedding models, including E5-V \cite{jiang2024e5}, MM-Embed \cite{lin2025mm}, and jina-clip-v2 \cite{koukounas2024jina}, further show the broader trend of using single-vector representations for efficient text-image retrieval. VDocRetriever further introduces document-oriented training, but its limited training data can lead to weak generalization on diverse VDR benchmarks \cite{Tanaka_2025_CVPR}. In contrast, Qwen3-VL-Embedding is trained with a larger volume of document data, enabling its single-vector representations to better encode full-page document information \cite{li2026qwen3}. Nevertheless, all page-level single-vector methods still compress text, layout, charts, and visual elements into one global vector, so query-relevant fine-grained evidence can be diluted by overall page semantics. As a result, they remain less effective than token-level multi-vector models on complex documents.

\paragraph{Motivation}

Inspired by both paradigms, we propose ChunkingVDR, a chunk-level VDR framework that treats page chunks as retrieval units encoded by a single-vector VLM. It adds only a small number of vectors beyond page-level retrieval while remaining substantially more efficient than token-level multi-vector methods. This design better balances retrieval effectiveness, storage, and latency while retaining the strong representations of the pretrained VLM embedding backbone.

\section{Methodology}

\subsection{Overview}
Single-vector VLM embeddings enable efficient large-scale VDR, but compressing an entire page into one vector can obscure fine-grained evidence. We propose \textbf{ChunkingVDR}, a chunk-level retrieval framework that represents each page view with a single vector while explicitly organizing multiple local page views. It comprises the \textbf{Axial Chunking-Pyramid (ACP)} for constructing multi-scale horizontal and vertical chunks, the \textbf{Lightweight Residual Alignment Adapter} trained with MN-InfoNCE for calibrating query and chunk-view representations, and \textbf{Two-Route Multi-Scale Retrieval (TMR)} for selecting and aggregating query-relevant evidence across scales. Together, these modules enable local-evidence-aware retrieval without expensive token-level late interaction. Pseudocode is provided in the appendix.

\subsection{Axial Chunking-Pyramid}

Single-vector visual document embedding models encode full pages and local views, but regular grids may disrupt semantic continuity of paragraphs, tables, and image regions. We construct an \textbf{Axial Chunking-Pyramid} (ACP), which retains the full-page view $v_{\text{full}}$ as the global node and builds multi-scale local views along horizontal and vertical axes. Horizontal bands preserve long-range text-line context, while vertical columns cover structured layout regions. By default, ACP uses finer horizontal splits and more conservative vertical splits to preserve local context. The axial pyramid for page $d$ is

\begin{equation}
\begin{aligned}
\mathcal{V}_d =
\{v_{\mathrm{full}}\}
\cup
\bigcup_{\ell \in L_H} \mathcal{V}^{H,\ell}_d
\cup
\bigcup_{\ell \in L_V} \mathcal{V}^{V,\ell}_d ,
\end{aligned}
\end{equation}
here, \(L_H=\{2,\ldots,K_H\}\) and \(L_V=\{2,\ldots,K_V\}\) denote the partition scales along the horizontal and vertical axes, respectively. The view set \(\mathcal{V}_d\) contains the full-page view \(v_{\mathrm{full}}\), the horizontal-band views \(\mathcal{V}^{H,\ell}_d\), and the vertical-column views \(\mathcal{V}^{V,\ell}_d\). Specifically, \(\mathcal{V}^{H,\ell}_d\) denotes the set of chunks obtained by dividing page \(d\) into \(\ell\) horizontal bands, while \(\mathcal{V}^{V,\ell}_d\) denotes the set of chunks obtained by dividing page \(d\) into \(\ell\) vertical columns. Each page view \(v_i \in \mathcal{V}_d\) is encoded by a single-vector visual document embedding model \(f_{\mathrm{image}}\), yielding an \(\ell_2\)-normalized base representation \(x_i\). Similarly, the query is encoded as \(x_q\).

\subsection{Residual Adapter with Multi-Node Contrastive Learning}
To further enhance local evidence representations, we introduce a \textbf{Lightweight Residual Adapter} to adjust the base embeddings. The Adapter is designed to improve the matching ability of chunks at different scales with query-relevant evidence, while preserving the original cross-modal representation capability of the base model. Consistent with the base embedding model, the same Adapter is shared by the query side and the document side. For any original embedding $x$ produced by the base model, the adapted representation is $z = \operatorname{norm}\left(x + \alpha \operatorname{Adapter}(x)\right)$, where $\operatorname{norm}(\cdot)$ denotes $\ell_2$ normalization and learnable $\alpha$ controls the strength of the Adapter update. During training and inference, the original query embedding $x_q$ and each chunk-view embedding $x_i$ are processed simultaneously by this shared Adapter to obtain $z_q$ and $z_i$. This shared residual design preserves the original capability of the base model while allowing lightweight corrections toward local evidence alignment.

\textbf{MN-InfoNCE} trains the Adapter from page-level relevance labels, although evidence may occur in only a few local chunks. Positive pages can therefore contain irrelevant views, and an isolated high similarity may be spurious. We first select the top-$K$ local similarities and then aggregate them through a temperature-scaled logarithm of their mean exponentiated values. This provides a soft alternative to taking only the maximum and yields smoother supervision. The full-page view is excluded to focus on fine-grained query-chunk alignment. Given a local chunk-view set \(D=\{v_i\}_{i=1}^{n_D}\), let \(\mathcal{T}_K(q,D)\) denote the top-$K$ values in \(\{z_q^\top z_i\}_{i=1}^{n_D}\). The training score is:

\begin{equation}
S(q,D) = \tau_s \cdot \log \left( \frac{1}{K} \sum_{a \in \mathcal{T}_K(q,D)} \exp\left(\frac{a}{\tau_s}\right) \right).
\end{equation}

Top-$K$ filters low-relevance views, while exponential weighting emphasizes stronger candidates without discarding the others. As $\tau_s$ approaches zero, the score approaches the maximum. Larger values distribute weight more evenly. The score thus preserves the strongest evidence, incorporates other high-confidence chunks, and supplies smoother gradients. For each training instance \((q, D^+, D^-_1, \ldots, D^-_m)\), we optimize the Adapter through InfoNCE-based \cite{he2020momentum} multi-node contrastive learning:

\begin{equation}
    \mathcal{L} = -\log \frac{ \exp(S(q,D^+) / \tau_c) }{ \exp(S(q,D^+) / \tau_c) + \sum_{j=1}^{m} \exp(S(q,D^-_j) / \tau_c) }.
\end{equation}

Here, \(\tau_c\) is the contrastive temperature. Training and inference use different scores because training should strengthen local evidence alignment, whereas retrieval over many candidate pages requires RouteScore to balance full-page relevance with scale-ordered local evidence for robust ranking.

\subsection{Two-Route Multi-Scale Retrieval}

Based on the constructed and adapted page views, we introduce \textbf{Two-Route Multi-Scale Retrieval} (TMR), a scale-ordered view retrieval strategy for aggregating local evidence. Instead of relying on only the highest-scoring chunk across the entire page pyramid, TMR retrieves one query-relevant view at each split scale along the horizontal and vertical routes. We refer to the scale-ordered collection of selected views along each axis as an evidence route. Each route captures evidence at multiple granularities, while the two axes provide complementary coverage of reading and layout structures.

Given an adapted query representation $z_q$, the relevance of a chunk-view node $u$ is defined as $s_u=\cos(z_q,z_u)$. For an axis $A\in\{H,V\}$, let $(\ell_1,\ldots,\ell_m)$ denote its ordered partition scales. At scale $\ell_k$, the candidate set $C_k^A=\mathcal{V}^{A,\ell_k}_d$ contains all chunk views on that axis at the current scale. TMR independently retrieves the most query-relevant view from each candidate set:
\begin{equation}
t_k^A = \arg\max_{u \in C_k^A} s_u.
\end{equation}

The resulting evidence route is $P^A=\{v_{\mathrm{full}},t_1^A,\ldots,t_m^A\}$. Selection at different scales is independent, so the views are not required to satisfy parent-child containment or spatial overlap. This preserves the complete candidate set at every scale and allows all scale-wise selections to be computed in parallel. TMR then aggregates the strongest match, the average multi-scale support, and the full-page context:

\begin{equation} \label{eq3}
    \operatorname{RouteScore}(P) = \max_{t \in P} s_t + \frac{1}{|P|} \sum_{t \in P} s_t +  s_{\mathrm{full}} . 
\end{equation}

The final page score is $S_d=\max\left(\operatorname{RouteScore}(P^H),\operatorname{RouteScore}(P^V)\right)$. The maximum and $s_{\mathrm{full}}$ terms may overlap, should upweighting full-page evidence when it yields the max score.

\section{Experiments}
\subsection{Experimental Setup}

\begin{table*}[htbp]
    \centering
    \caption{Domain-wise performance of VDR models. Best and second-best results within each group are \textbf{bolded} and \underline{underlined}. The subscripts and the Ratio report performance relative to Nemotron-ColEmbed-8B.}
    \label{tab:vdr_performance}
    \resizebox{\textwidth}{!}{
    \begin{tabular}{l c c c c c c c c c c c}
        \toprule
        \textbf{Model} & \textbf{Year / Venue (Org.)} & \textbf{CompSci} & \textbf{Energy} & \textbf{FinanceEn} & \textbf{FinanceFr} & \textbf{HR} & \textbf{Industrial} & \textbf{Pharma} & \textbf{Physics} & \textbf{Avg} & \textbf{Ratio} \\
        \midrule
        \multicolumn{12}{l}{\textbf{Token-level Multi-vector VDR} \textit{(MaxSim scoring)}} \\
        \midrule
        Nemotron-ColEmbed-8B & 2026 / NVIDIA & \textbf{79.21} & \textbf{70.09} & \textbf{67.24} & \textbf{51.49} & \textbf{66.73} & \textbf{56.61} & \textbf{67.48} & \textbf{50.78} & \textbf{63.70} & \textbf{1.00} \\
        \quad + \textit{LightColPali-8B} & 2025 / ACL & 75.71 & 64.15 & 55.35 & 42.20 & 57.10 & 48.34 & 63.06 & 49.81 & 56.97 & 0.89 \\
        Tomoro-ColQwen3-8B & 2025 / TomoroAI & 75.01 & \underline{68.83} & \underline{65.34} & \underline{49.16} & \underline{64.17} & \underline{54.65} & \underline{66.36} & \underline{50.12} & \underline{61.71} & \underline{0.97} \\
        Nemotron-ColEmbed-4B & 2026 / NVIDIA & \underline{78.56} & 67.48 & 65.02 & 49.01 & 62.39 & 53.91 & 66.10 & 48.86 & 61.42 & 0.96 \\
        Tomoro-ColQwen3-4B & 2025 / TomoroAI & 75.36 & 66.98 & 63.96 & 46.68 & 60.30 & 54.38 & 66.08 & 49.48 & 60.40 & 0.95 \\
        Llama-ColEmbed-3B & 2025 / NVIDIA & 75.16 & 62.07 & 60.88 & 43.77 & 58.69 & 47.09 & 63.74 & 45.13 & 57.07 & 0.90 \\
        RegionRet-7B & 2026 / AAAI & 67.56 & 57.63 & 46.73 & 38.99 & 48.61 & 35.97 & 52.73 & 45.23 & 49.18 & 0.77 \\
        \midrule
        \multicolumn{12}{l}{\textbf{Single-vector Encoder-based VDR}} \\
        \midrule
        \multicolumn{12}{l}{\textit{(Page-level representation, cosine scoring)}} \\
        Qwen3-VL-Embed-8B & 2026 / Tongyi & \underline{76.21}$_{96.21\%}$ & \underline{64.80}$_{92.45\%}$ & \underline{62.48}$_{92.92\%}$ & \underline{45.53}$_{88.42\%}$ & \underline{59.60}$_{89.32\%}$ & \underline{48.62}$_{85.89\%}$ & \underline{66.71}$_{98.86\%}$ & \underline{47.95}$_{94.43\%}$ & \underline{58.99}$_{92.61\%}$ & \underline{0.93} \\
        Qwen3-VL-Embed-2B & 2026 / Tongyi & 72.07$_{90.99\%}$ & 58.32$_{83.21\%}$ & 56.17$_{83.54\%}$ & 35.04$_{68.05\%}$ & 52.14$_{78.14\%}$ & 40.36$_{71.29\%}$ & 62.25$_{92.25\%}$ & 46.04$_{90.67\%}$ & 52.80$_{82.89\%}$ & 0.83 \\
        Ops-MM-Embed-v1-7B & 2025 / OpenSearch-AI & 67.09$_{84.70\%}$ & 50.88$_{72.59\%}$ & 49.62$_{73.80\%}$ & 32.77$_{63.64\%}$ & 43.73$_{65.53\%}$ & 34.20$_{60.41\%}$ & 56.86$_{84.26\%}$ & 43.00$_{84.68\%}$ & 47.27$_{74.21\%}$ & 0.74 \\
        VDocRetriever & 2025 / CVPR & 10.41$_{13.14\%}$ & 0.65$_{0.93\%}$ & 0.43$_{0.64\%}$ & 0.14$_{0.27\%}$ & 0.00$_{0.00\%}$ & 0.29$_{0.51\%}$ & 6.89$_{10.21\%}$ & 15.87$_{31.25\%}$ & 4.33$_{6.80\%}$ & 0.07 \\
        \multicolumn{12}{l}{\textit{(Chunk-level representation, route scoring)}} \\
        \textbf{ChunkingVDR-8B (Ours)} & - & \textbf{78.30}$_{98.85\%}$ & \textbf{67.73}$_{96.63\%}$ & \textbf{64.10}$_{95.33\%}$ & \textbf{47.80}$_{92.83\%}$ & \textbf{62.65}$_{93.89\%}$ & \textbf{50.84}$_{89.81\%}$ & \textbf{67.98}$_{100.74\%}$ & \textbf{49.30}$_{97.09\%}$ & \textbf{61.09}$_{95.90\%}$ & \textbf{0.96} \\
        \textbf{ChunkingVDR-7B (Ours)} & - & 72.36$_{91.35\%}$ & 57.17$_{81.57\%}$ & 52.54$_{78.14\%}$ & 36.40$_{70.69\%}$ & 49.89$_{74.76\%}$ & 38.25$_{67.57\%}$ & 59.99$_{88.90\%}$ & 45.66$_{89.92\%}$ & 51.53$_{80.89\%}$ & 0.81 \\
        \textbf{ChunkingVDR-2B (Ours)} & - & 74.79$_{94.42\%}$ & 62.06$_{88.54\%}$ & 58.60$_{87.15\%}$ & 38.47$_{74.71\%}$ & 55.67$_{83.43\%}$ & 46.02$_{81.29\%}$ & 63.62$_{94.28\%}$ & 47.88$_{94.29\%}$ & 55.89$_{87.74\%}$ & 0.88 \\
        
        \bottomrule
    \end{tabular}
    }
\end{table*}

\begin{figure*}[t]
\centering
\includegraphics[width=0.94\textwidth]{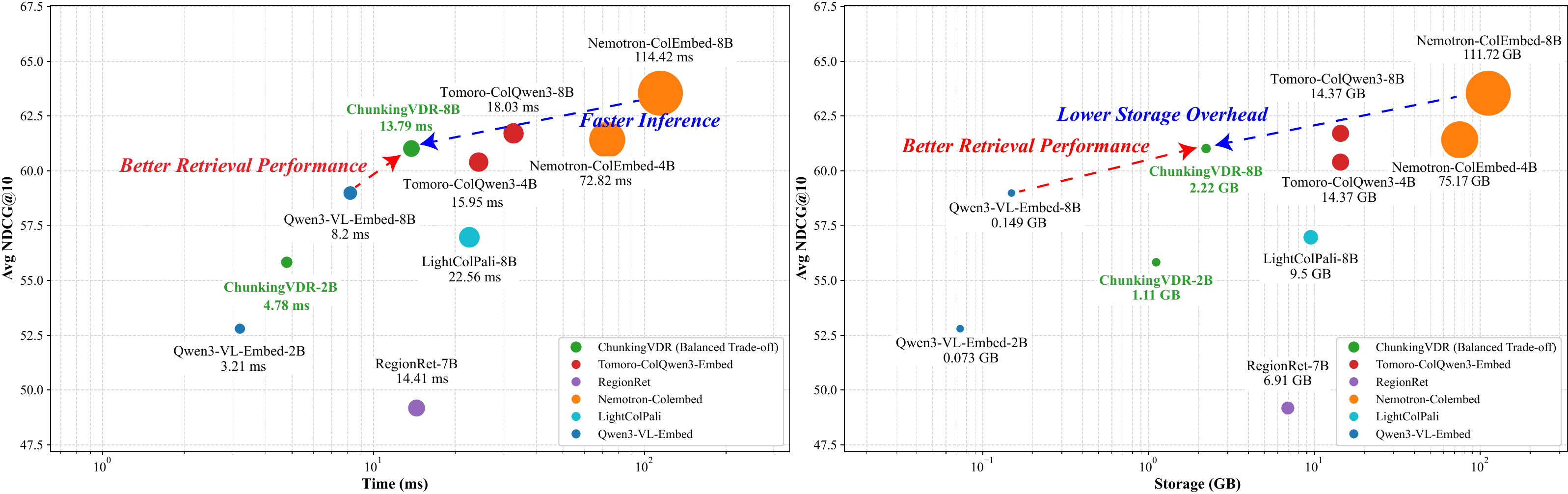}
\caption{Efficiency-performance comparison of VDR models. Left: $\mathrm{NDCG}@10$ versus inference time under the same retrieval batchsize, where latency is measured as the average time per query. Right: $\mathrm{NDCG}@10$ versus embedding storage.}
\label{storage-time}
\end{figure*}

\textbf{Datasets and Evaluation} The ViDoRe v3 \cite{loison2026vidore} benchmark contains eight English and French subsets across finance, human resources, energy, industry, pharmaceuticals, physics, and computer science. It includes $14{,}514$ queries and $19{,}252$ document pages. Following the standard protocol used by existing baselines, we report $\mathrm{NDCG}@10$ for each subset and the average across all subsets. Further details of the evaluation metric, baseline reproduction, statistical significance tests, and random-seed analysis are provided in the appendix.
For Adapter training, we randomly sample $50{,}000$ image-text pairs from the ColPali training split \cite{faysse2025colpali}, which has no overlap with ViDoRe v3 under the version setting.

\noindent\textbf{Baselines} We compare ChunkingVDR with state-of-the-art multi-vector and single-vector models. The multi-vector baselines cover different scales, including nemotron-colembed-vl-8b-v2 \cite{moreira2026nemotron}, tomoro-colqwen3-embed-8b \cite{huang2025beyond}, nemotron-colembed-vl-4b-v2 \cite{moreira2026nemotron}, tomoro-colqwen3-embed-4b \cite{huang2025beyond}, llama-nemoretriever-colembed-3b-v1 \cite{moreira2026nemotron}, and RegionRet-7B \cite{li2026regionrag}. These methods perform token-level VDR with multiple document representations for fine-grained matching. LightColPali \cite{ma2025towards} compresses document-side tokens to $64$ while leaving query-side tokens unchanged. The single-vector baselines include Qwen3-VL-Embedding-8B, Qwen3-VL-Embedding-2B \cite{li2026qwen3}, Ops-MM-embedding-v1-7B\footnote{\url{https://huggingface.co/OpenSearch-AI}}, and VDocRetriever-Phi3-vision \cite{Tanaka_2025_CVPR}, where the Qwen3-VL-Embedding models also serve as ChunkingVDR backbones. All baselines are publicly evaluated on ViDoRe v3 or follow the same evaluation protocol.

\noindent\textbf{Implementation Details} Multi-vector models such as nemotron-colembed-vl-8b-v2 store hundreds to thousands of vectors per page, whereas Qwen3-VL-Embedding-8B stores one. ChunkingVDR stores $15$ vectors by default: one full-page, $9$ horizontal chunks, and $5$ vertical chunks. At inference, pages are limited to $1{,}310{,}720$ pixels with a batch size of $128$. For training and inference, ACP uses horizontal splits $\{2,3,4\}$ and vertical splits $\{2,3\}$. The Adapter is trained for $2$ epochs with a batch size of $32$ and a learning rate of $1 \times 10^{-4}$, while the learnable residual weight $\alpha$ is initialized to $0.1$. MN-InfoNCE uses two negative pages, $K=2$, aggregation temperature $\tau_s=0.1$, and contrastive temperature $\tau_c=0.1$. The final checkpoint is used for inference. All methods use the same storage format and precision and are evaluated on one NVIDIA A800 GPU, where the approximately $17\mathrm{M}$-parameter Adapter trains within 1h, further details are provided in the appendix.

\subsection{Main Results}

\paragraph{Retrieval Performance Evaluation}

Table \ref{tab:vdr_performance} shows that ChunkingVDR improves single-vector backbones and approaches token-level performance. ChunkingVDR-8B(2B) is based on Qwen3-VL-Embed-8B(2B), while ChunkingVDR-7B is based on Ops-MM-Embed-v1-7B. ChunkingVDR-8B improves Qwen3-VL-Embed-8B by $2.10$ points on average, while ChunkingVDR-2B improves its backbone by $3.09$ points. On Ops-MM-Embed-v1-7B, ChunkingVDR-7B raises mean $\mathrm{NDCG}@10$ from $47.27$ to $51.53$ ($+4.26$ points). All eight domains improve, with the largest gains on Energy ($+6.29$) and HR ($+6.16$). The 8B variant also retains about $96\%$ of the performance of the strongest token-level model, Nemotron-ColEmbed-8B. In contrast, LightColPali-8B compresses document-side tokens to $64$ but reduces the average $\mathrm{NDCG}@10$ from $63.70$ to $56.97$. Across subsets, the largest 8B gain appears on HR ($+3.05$ points), followed by Energy ($+2.93$ points), while the 2B variant improves most on Industrial ($+5.66$ points), followed by Energy ($+3.74$ points). The evidence in these domains is more localized, allowing ChunkingVDR to benefit more from its chunk-level design. Although RegionRet-7B explicitly enhances page evidence regions, ChunkingVDR-8B offers a more efficient and deployment-friendly way to adapt a strong foundation model through structured chunk aggregation and lightweight Adapter calibration, outperforming RegionRet-7B by $11.91$ points on average. Among single-vector methods, it performs best on Computer Science and Pharma, retaining $98.85\%$ and $100.74\%$ of Nemotron-ColEmbed-8B's performance. These results show that ChunkingVDR outperforms page-level models while preserving the performance of token-level models to a greater extent.

\noindent\textbf{Storage and Latency Evaluation} Token-level models such as Nemotron-ColEmbed achieve strong retrieval performance but incur substantial storage and latency overhead. As shown in Figure~\ref{storage-time}, Nemotron-ColEmbed-8B and Nemotron-ColEmbed-4B require $111.72\mathrm{GB}$ and $75.17\mathrm{GB}$ of embedding storage and incur inference latencies of $114.42\mathrm{ms}$ and $72.82\mathrm{ms}$, respectively. The Tomoro-ColQwen3 series reduces storage by lowering the embedding dimension, yet its $14.37\mathrm{GB}$ index remains about $6.5$ times larger than that of ChunkingVDR-8B. LightColPali-8B reduces storage through token compression, but its remaining late-interaction latency and substantial performance loss make it difficult to balance storage, latency, and retrieval effectiveness. Qwen3-VL-Embed-8B stores one vector per page, requiring $0.149\mathrm{GB}$ with latency as low as $8.2\mathrm{ms}$, but performs worse in retrieval. In contrast, ChunkingVDR provides a better trade-off with a coarse-grained index that is larger than page-level single-vector indexes but far smaller than dense token-level indexes. ChunkingVDR-8B requires $2.22\mathrm{GB}$ of storage and $13.79\mathrm{ms}$ of latency, corresponding to $1.99\%$ and $12.05\%$ of Nemotron-ColEmbed-8B, while retaining $95.90\%$ of its performance.

In summary, ChunkingVDR substantially narrows the effectiveness gap between page-level single-vector and token-level multi-vector retrieval while maintaining much lower storage and latency than dense token-level models.

\begin{table}[t]
    \centering
    \caption{Average performance progression from the base backbone to ACP, TMR, and Adapter training.}
    \label{tab:ablation_progression}
    \resizebox{0.9\columnwidth}{!}{
    \begin{tabular}{l c c}
        \toprule
        \textbf{Stage} & \textbf{ChunkingVDR-2B} & \textbf{ChunkingVDR-8B} \\
        \midrule
        Base & 52.80 & 58.99 \\
        + ACP & 54.76 ($\uparrow$ +1.96) & 60.38 ($\uparrow$ +1.39) \\
        + TMR (w/o train) & 55.56 ($\uparrow$ +0.80) & 60.66 ($\uparrow$ +0.29) \\
        + Adapter (w/ InfoNCE) & 55.28 (\textcolor{blue}{$\downarrow$} -0.28) & 60.69 ($\uparrow$ +0.02) \\
        \rowcolor{cyan!10} + Adapter (w/ MN-InfoNCE) & \textbf{55.89} ($\uparrow$ +0.33) & \textbf{61.09} ($\uparrow$ +0.42) \\
        \midrule
        Total $\Delta$ & $\uparrow$ +3.09 & $\uparrow$ +2.10 \\
        \bottomrule
    \end{tabular}
    }
\end{table}

\begin{table}[t]
    \centering
    \caption{Ablation on chunking strategy.}
    \label{tab:ablation_chunking}
    \resizebox{0.90\columnwidth}{!}{
    \begin{tabular}{l c c}
        \toprule
        \textbf{Setting} & \textbf{Qwen3-VL-Embed-2B} & \textbf{Qwen3-VL-Embed-8B} \\
        \midrule
        Base       & 52.80 & 58.99 \\
        Grid       & 44.64 & 49.41 \\
        OCR-Region & 43.03 & 46.75 \\
        \rowcolor{cyan!10} ACP & \textbf{54.76} & \textbf{60.38} \\
        \bottomrule
    \end{tabular}
    }
\end{table}

\begin{table}[t]
    \centering
    \caption{Ablation on route selection and aggregation.}
    \label{tab:ablation_route}
    \resizebox{0.80\columnwidth}{!}{
    \begin{tabular}{l c c}
        \toprule
        \textbf{Setting} & \textbf{ChunkingVDR-2B} & \textbf{ChunkingVDR-8B} \\
        \midrule
        vertical   & 53.36 & 59.13 \\
        horizontal & 55.20 & 60.70 \\
\rowcolor{cyan!10} both & \textbf{55.89} & \textbf{61.09} \\
        \midrule
        Max-Sim    & 55.29 & 60.64 \\
        Mean-Sim   & 45.76 & 51.52 \\
        Max+Mean & 52.72 & 58.41 \\
        TMR w/o full & 55.82 & 60.89 \\
        \rowcolor{cyan!10} TMR & \textbf{55.89} & \textbf{61.09} \\
        \bottomrule
    \end{tabular}
    }
\end{table}

\subsection{Ablation and Analysis}

\paragraph{Ablation on Modules}
Table~\ref{tab:ablation_progression} summarizes the average performance changes as ChunkingVDR progressively adds ACP, TMR, and Adapter training to the base Qwen3-VL-Embedding backbone. For the $2$B backbone, ACP contributes the largest gain, improving the average score from $52.80$ to $54.76$ ($+1.96$). Adding TMR further raises performance to $55.56$ ($+0.80$), and Adapter training reaches $55.89$ ($+0.33$), yielding a total improvement of $+3.09$. The $8$B backbone follows the same pattern, improving from $58.99$ to $60.38$ with ACP ($+1.39$), to $60.66$ with TMR ($+0.29$), and to $61.09$ after Adapter training ($+0.42$), for a total gain of $+2.10$. Although the gains brought by the Adapter appear modest, they demonstrate that chunk representations can be effectively aligned and made more robust without altering the backbone representation space. These trends show that ACP provides the primary improvement by exposing local evidence, while TMR and Adapter training provide complementary gains through route-level aggregation and representation calibration.

\paragraph{Ablation on Chunking Strategy}
We compare ACP with two alternative chunking strategies using the Qwen3-VL-Embedding: uniform 3×3 grid partitioning (Grid) and OCR-based recognized regions (OCR-Region). Table~\ref{tab:ablation_chunking} reports the average $\mathrm{NDCG}@10$ across all eight ViDoRe v3 subsets. Grid and OCR-Region both reduce the average score below the original full-page backbone, from $52.80$ to $44.64$ and $43.03$ under the $2$B setting, and from $58.99$ to $49.41$ and $46.75$ under the $8$B setting. In contrast, ACP improves the average score to $54.76$ and $60.38$, respectively, corresponding to gains of $+1.96$ and $+1.39$ over the base backbone. This indicates that regular cells and OCR-derived regions are not sufficiently reliable for page-level retrieval, while ACP preserves reading and layout continuity and exposes multi-scale local evidence more effectively.

\noindent\textbf{Ablation on Route Selection and Aggregation}
Keeping other modules unchanged, we evaluate TMR in dual-route, horizontal-only, and vertical-only modes, and compare it with Max-Sim, Mean-Sim, and Max+Mean. Max-Sim uses the maximum similarity among ACP chunks as the page score, while Mean-Sim averages the top $5$ chunks. Max+Mean sums the maximum and mean query-view cosine similarities over all $15$ views, including the full page, with unit weights and no route grouping or node selection. As shown in Table~\ref{tab:ablation_route}, horizontal-only retrieval is stronger than vertical-only retrieval on average, reaching $55.20$ versus $53.36$ for ChunkingVDR-2B and $60.70$ versus $59.13$ for ChunkingVDR-8B. Combining both routes achieves the best average scores of $55.89$ and $61.09$, showing that horizontal and vertical routes provide complementary evidence. TMR also outperforms Max-Sim, while Mean-Sim drops sharply to $45.76$ and $51.52$. Max+Mean scores $52.72$/$58.41$ on $2$B/$8$B, below TMR without the extra $s_{\mathrm{full}}$ term ($55.82$/$60.89$), supporting selection and aggregation by axis and scale.

\noindent\textbf{Ablation on Adapter Training} The adapter is trained with the MN-InfoNCE objective, adapting the original embedding space to the chunk-level page representations generated by ACP. As shown in Table~\ref{tab:ablation_progression}, compared with the training-free TMR setting, adapter training brings stable average performance gains. ChunkingVDR-2B improves from $55.56$ to $55.89$, and ChunkingVDR-8B improves from $60.66$ to $61.09$. In addition, MN-InfoNCE consistently outperforms standard InfoNCE, while InfoNCE even decreases the score of the 2B model from $55.56$ to $55.28$. This suggests that directly applying InfoNCE may damage the model's original representation ability. Notably, the adapter contains only about $17$M parameters and is trained with MN-InfoNCE, enabling it to optimize chunk-level representations and alleviate the scale discrepancy between full-page images and local chunk images. It can serve as a lightweight representation calibration module.

\begin{figure}[t]
\centering
\includegraphics[width=1.0\columnwidth]{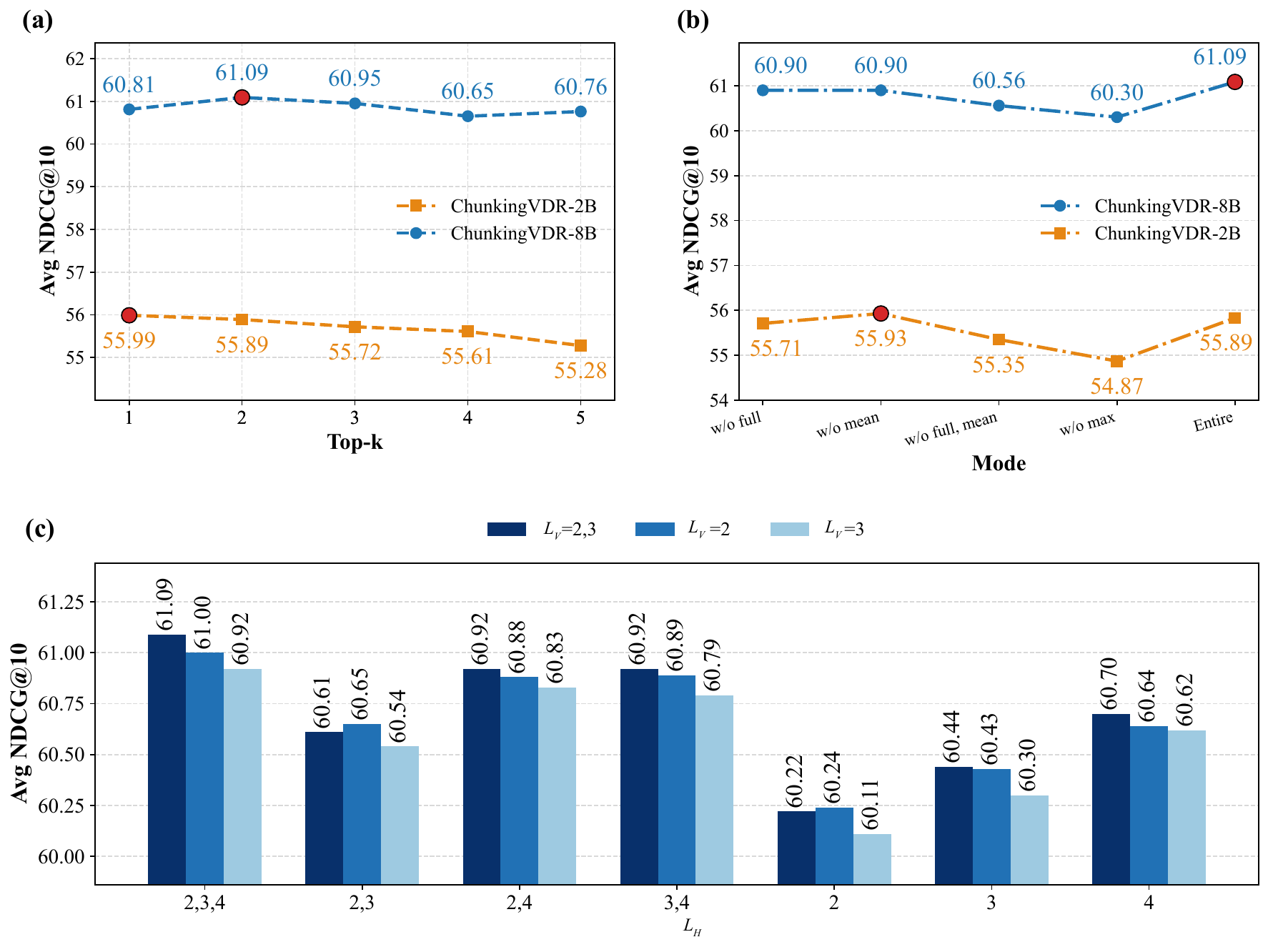}
\caption{Hyperparameter sensitivity analysis of ChunkingVDR. (a) Training-time top-$K$. (b) RouteScore components. (c) ACP split configurations on ChunkingVDR-8B.}
\label{params_group_figure}
\end{figure}

\begin{figure}[t]
\centering
\includegraphics[width=1.0\columnwidth]{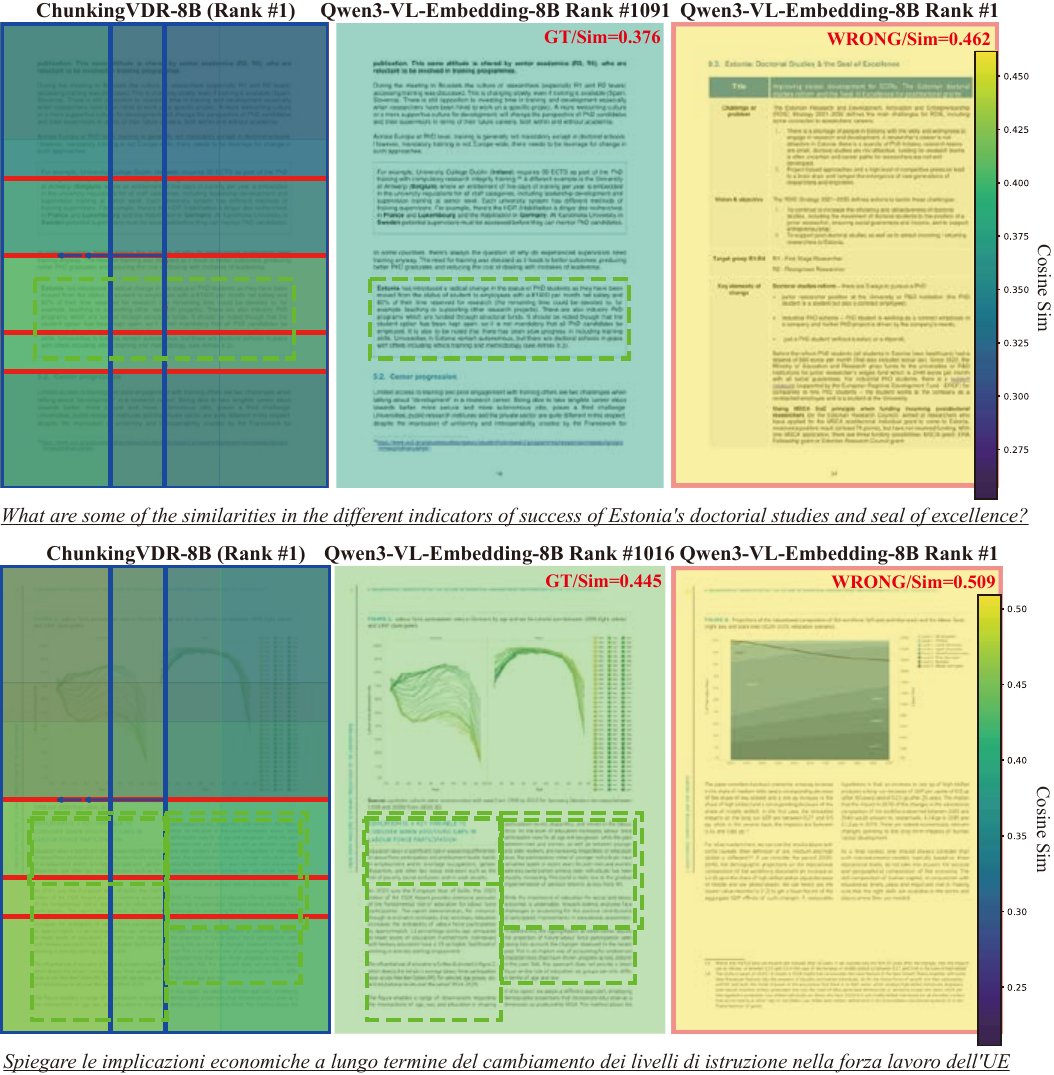}
\caption{Cases visualization. Left to right: ChunkingVDR-8B Rank~\#1, GT page with its Qwen3-VL-Embedding-8B rank, and Qwen3-VL-Embedding-8B Rank~\#1. Yellow indicates higher similarity, and green boxes mark GT regions.}
\label{viz}
\end{figure}

\noindent\textbf{Hyperparameter Sensitivity Analysis} Our default hyperparameters follow design principles rather than benchmark-driven optimization. For top-$K$ aggregation, the training score should avoid domination by an isolated maximum without introducing excessive irrelevant evidence. Figure~\ref{params_group_figure}(a) shows that ChunkingVDR-8B achieves the second-best performance when $K=1$, while excessive $K$ introduces non-critical chunks and weakens supervision. ChunkingVDR-2B performs best at $K=1$, with only a slight decline at $K=2$. We attribute this difference to the more diverse representation space of the $8$B model, where relying on a single chunk may increase interference from spurious evidence. For both the $8$B and $2$B models, $K=2$ yields stable performance, whereas further increasing $K$ causes a clear degradation. These results support our choice of $K$. For RouteScore, the max, full-page, and mean terms are intended to represent local salience, global relevance, and support grouped by axis and scale. Figure~\ref{params_group_figure}(b) shows that removing any component decreases the average score of ChunkingVDR-8B, whereas removing mean leaves the performance of ChunkingVDR-2B nearly unchanged. This confirms the scoring components' complementary roles and indicates that mean affects the $8$B model more while remaining compatible with the $2$B model's scoring stability. Finally, $L_H=\{2,3,4\}$ and $L_V=\{2,3\}$ are chosen through visual inspection to balance local granularity with semantic completeness. Four-way horizontal partitioning generally preserves coherent local content, while vertical partitioning beyond three parts begins to fragment semantic regions. Figure~\ref{params_group_figure}(c) shows that reduced or single-scale configurations are less robust, validating the principles behind the default multi-scale settings.

\paragraph{Cases Visualization}
We select single-column and double-column document pages for visualization analysis. As shown in Figure~\ref{viz}, benefiting from chunk-level representations, ChunkingVDR-8B can attend to different local regions on the page. Some chunks exhibit stronger yellow responses, indicating higher similarity to the query, which enables more accurate matching with the ground-truth evidence regions. In contrast, Qwen3-VL-Embedding-8B adopts a full-page single-vector representation, where local evidence can be diluted by global semantics and irrelevant pages may dominate the ranking. For single-column documents that mainly follow a horizontal reading order, ChunkingVDR forms more region-specific attention. For double-column documents with more complex vertical reading structures, intersecting horizontal and vertical chunks jointly help the model localize the GT regions.

\section{Conclusion}

We proposed ChunkingVDR, a chunk-level VDR framework that exposes local evidence through coarse-grained multi-vector page representations with one vector per chunk. ACP organizes page evidence, a lightweight Residual Alignment Adapter aligns query-chunk representations, and TMR selects relevant views. On ViDoRe v3, ChunkingVDR improves single-vector backbones, approaches token-level multi-vector models, and balances performance, storage, and latency. It bridges page-level efficiency and fine-grained evidence access. These results show that mainstream VDR backbones can be improved by adapting, and selecting structured local evidence without costly token-level interaction.

\section*{Acknowledgements}

This work is supported by the Key-Area Research and Development Program of Guangdong Province (Grant No.~2024B0101040004), the Guangdong Basic and Applied Basic Research Foundation (Grant No.~2025A1515011203), the 2025 Guangzhou Industry Collaborative Innovation Center Construction Special Funding (Grant No.~SL2024B04J00047) and  the Key R\&D and AchievementTransformation Program of Inner Mongolia Autonomous Region under Grant (Grant No.~2025YFHH0014). This work is also partially supported by the High Performance Computing Platform of South China University of Technology.

\bigskip
\bibliography{references}

\clearpage
\appendix
\section{Technical Appendix}

\subsection{Reproducibility Statement}

For the implementation, see \url{https://github.com/zellee1998/ChunkingVDR}. We plan to release the trained Adapter checkpoints after publication.

\subsection{Detailed Experimental Settings}

\paragraph{Datasets and Evaluation}

The ViDoRe v3\footnote{\url{https://huggingface.co/collections/vidore/vidore-benchmark-v3}} \cite{loison2026vidore} benchmark contains eight subsets across finance, human resources, energy, industry, pharmaceuticals, physics, and computer science. Table~\ref{tab:vidore_stats} provides the detailed statistics for each subset. In total, ViDoRe v3 includes $14{,}514$ queries and $19{,}252$ document pages, consistent with the dataset summary used in the main paper.

\begin{table}[h]
    \centering
    \caption{Statistics of the ViDoRe v3 subsets used in our experiments.}
    \label{tab:vidore_stats}
    \begin{tabular}{lrr}
        \toprule
        \textbf{Subset} & \textbf{\#Queries} & \textbf{\#Pages} \\
        \midrule
        Computer Science & $1{,}290$ & $1{,}360$ \\
        Energy & $1{,}848$ & $2{,}225$ \\
        Finance (EN) & $1{,}854$ & $2{,}942$ \\
        Finance (FR) & $1{,}920$ & $2{,}384$ \\
        Human Resources & $1{,}908$ & $1{,}110$ \\
        Industrial & $1{,}698$ & $5{,}244$ \\
        Pharmaceuticals & $2{,}184$ & $2{,}313$ \\
        Physics & $1{,}812$ & $1{,}674$ \\
        \midrule
        Total & $14{,}514$ & $19{,}252$ \\
        \bottomrule
    \end{tabular}
\end{table}

\begin{figure*}[t]
\centering
\includegraphics[width=0.98\textwidth]{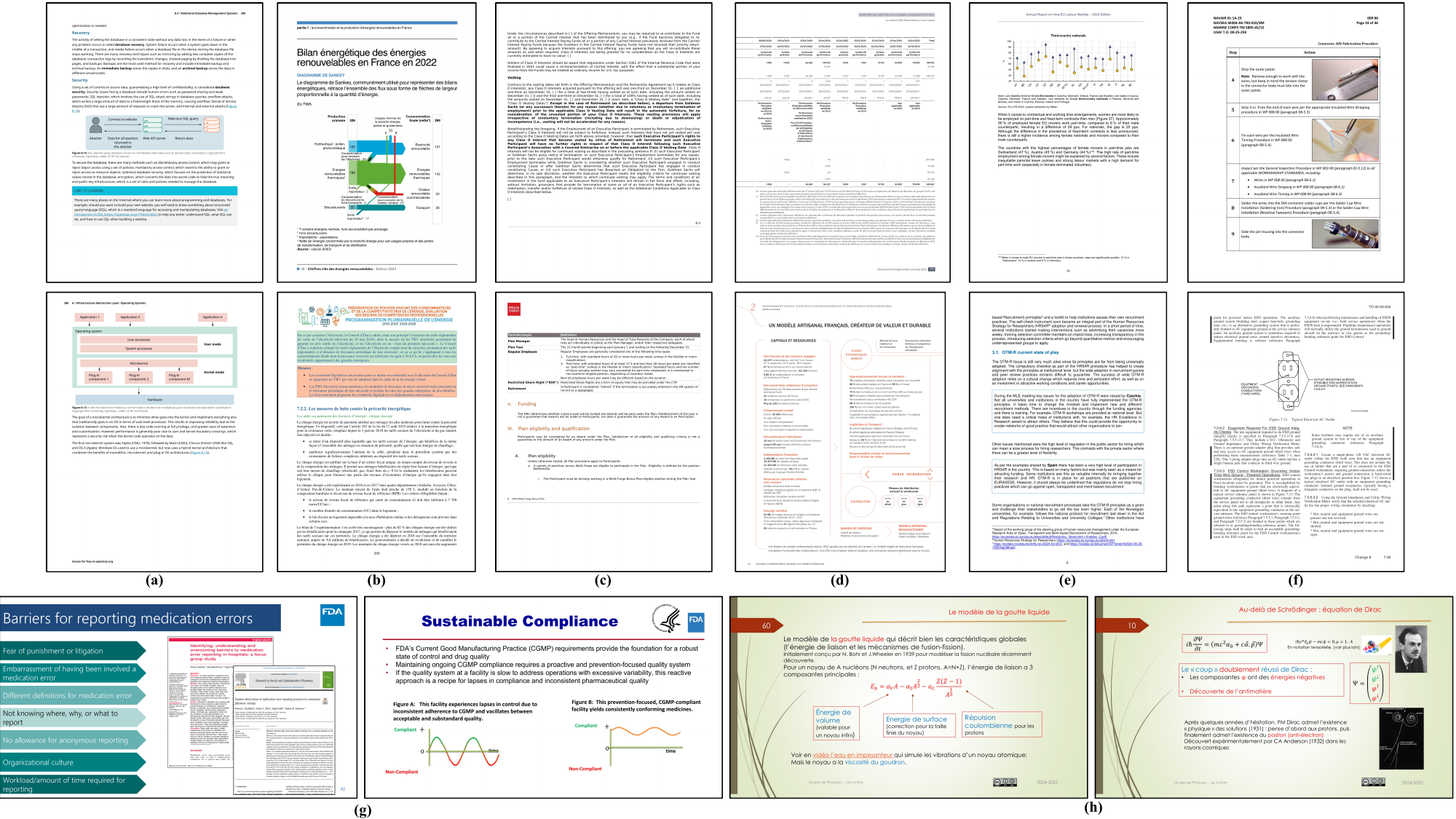}
\caption{Representative pages from the eight ViDoRe v3 subsets used in our evaluation. The examples follow the same order as Table~\ref{tab:vidore_stats}: (a) Computer Science, (b) Energy, (c) Finance (EN), (d) Finance (FR), (e) Human Resources, (f) Industrial, (g) Pharmaceuticals, and (h) Physics. Each subfigure shows sample pages from the corresponding subset, highlighting the benchmark's diverse document layouts, including dense text, tables, charts, procedural manuals, slides, formulas, and schematic figures.}
\label{fig:dataset_view}
\end{figure*}

The subsets cover heterogeneous document types and layouts, as illustrated in Figure~\ref{fig:dataset_view}. The Computer Science subset mainly contains educational and technical materials with code-related diagrams and explanatory text. The Energy subset includes reports and policy documents, often with French text, charts, and statistical summaries. The English and French Finance subsets cover financial reports, tables, regulatory text, and business documents. The Human Resources subset focuses on employment, labor, and organizational documents with chart-heavy and policy-oriented pages. The Industrial subset contains manuals, procedures, and engineering specifications, where visual evidence often appears in tables, numbered steps, and schematic figures. The Pharmaceuticals subset includes safety, compliance, and medical-document pages with slide-like layouts and embedded references. The Physics subset contains scientific and instructional pages with formulas, diagrams, and presentation-style content. These domain and layout variations make ViDoRe v3 a challenging benchmark for visual document retrieval, since relevant evidence may appear as dense text, tables, charts, diagrams, or localized visual regions.

Following the ViDoRe v3 protocol, we report normalized discounted cumulative gain at rank ten ($\mathrm{NDCG}@10$). Each relevant page in the top ten contributes to the score, and its contribution increases when it ranks higher. Since this metric already reflects relevant-page coverage, we omit $\mathrm{Recall}@10$ to avoid reporting a second measure of coverage. We also omit $\mathrm{Hit}@10$, which records only whether the top ten contain at least one relevant page. A query can have several relevant pages, and our retrieval evaluation includes no downstream question-answering task to determine whether a retrieved page provides the evidence needed to answer the query.

For a query, let $\mathrm{rel}_i$ denote the relevance label of the document page ranked at position $i$. The discounted cumulative gain is
\begin{equation}
\mathrm{DCG}@K = \sum_{i=1}^{K} \frac{2^{\mathrm{rel}_i}-1}{\log_2(i+1)}.
\end{equation}
Let $\mathrm{IDCG}@K$ be the maximum possible $\mathrm{DCG}@K$ obtained by sorting the candidate pages by their ground-truth relevance labels. The normalized score is then
\begin{equation}
\mathrm{NDCG}@K = \frac{\mathrm{DCG}@K}{\mathrm{IDCG}@K}.
\end{equation}
If $\mathrm{IDCG}@K=0$, the query contributes $0$ to the averaged $\mathrm{NDCG}@K$ score.

\paragraph{Baselines}

We use the same baseline groups as in the main paper. The token-level multi-vector VDR baselines cover ColEmbed, ColQwen, and region-enhanced retrievers \cite{moreira2026nemotron,huang2025beyond,li2026regionrag}. These models encode each document page into many patch-level or region-level vectors and perform fine-grained token-level matching. The page-level single-vector baselines cover Qwen3-VL-Embedding and VLM2Vec models \cite{li2026qwen3,jiang2024vlm2vec}, which compress each page into one global embedding. ChunkingVDR uses the Qwen3-VL-Embedding backbones but stores one full-page vector and $14$ chunk-level vectors per page, resulting in $15$ vectors per page. We therefore report it as a chunk-level multi-vector method with one vector per page view, rather than as a page-level single-vector method. Table~\ref{tab:baseline_config} summarizes the embedding dimension and average number of stored document vectors per page for each evaluated model.

\begin{table*}[t]
    \centering
    \caption{Embedding configurations of the evaluated VDR models. \#Vectors/Page denotes the average number of document vectors stored for each page. For page-level single-vector models, this value is $1$; for ChunkingVDR, it is $15$ by design because each full-page or chunk view is represented by one vector. ``--'' indicates that the value is not provided.}
    \label{tab:baseline_config}
    \resizebox{0.92\textwidth}{!}{
    \begin{tabular}{llrr}
        \toprule
        \textbf{Category} & \textbf{Model} & \textbf{Embedding Dim.} & \textbf{\#Vectors/Page} \\
        \midrule
        \multirow{6}{*}{Multi-vector VDR}
        & nemotron-colembed-vl-8b-v2 & $4{,}096$ & $773$ \\
        & nemotron-colembed-vl-4b-v2 & $2{,}560$ & $762$ \\
        & tomoro-colqwen3-embed-8b & $320$ & $1{,}251$ \\
        & tomoro-colqwen3-embed-4b & $320$ & $1{,}251$ \\
        & RegionRet-7B & $128$ & $1{,}483$ \\
        & llama-nemoretriever-colembed-3b-v1 & $512$ & -- \\
        \midrule
        \multirow{4}{*}{Single-vector VDR}
        & Qwen3-VL-Embedding-8B & $4{,}096$ & $1$ \\
        & Qwen3-VL-Embedding-2B & $2{,}048$ & $1$ \\
        & Ops-MM-Embed-v1-7B & $3{,}584$ & $1$ \\
        & VLM2Vec-Qwen2VL-7B & $3{,}584$ & $1$ \\
        \midrule
        \multirow{3}{*}{Chunk-level multi-vector VDR}
        & ChunkingVDR-8B & $4{,}096$ & $15$ \\
        & ChunkingVDR-2B & $2{,}048$ & $15$ \\
        & ChunkingVDR-7B & $3{,}584$ & $15$ \\
        \bottomrule
    \end{tabular}
    }
\end{table*}

\paragraph{Backbone Selection Criteria}

We select the backbone based on its ability to represent document pages before chunk-level optimization. On ViDoRe v3, VLM2Vec-Qwen2VL-7B\footnote{\url{https://huggingface.co/TIGER-Lab/VLM2Vec-Qwen2VL-7B}}, a general-domain multimodal embedding model, achieves only $4.65$ average $\mathrm{NDCG}@10$, indicating that general-purpose alignment alone is insufficient for reliable document-page representation. In contrast, Qwen3-VL-Embedding-8B achieves $58.99$ and benefits from large-scale document-oriented training and alignment, making it a substantially stronger foundation for VDR. We therefore use the Qwen3-VL-Embedding family as the ChunkingVDR backbones and evaluate both its $8$B and $2$B variants.

\paragraph{OCR-Region and Grid Settings}

For OCR-Region, we use PaddleOCR-VL-0.9B\footnote{\url{https://huggingface.co/PaddlePaddle/PaddleOCR-VL-0.9B}} to extract page layouts. The raw layouts include small icons, short text fragments, and irregular small regions that are unsuitable as retrieval chunks. We first retain the $64$ regions with the largest areas, which favors sufficiently large regions that preserve meaningful page content. We then filter out regions containing fewer than $15$ recognized characters and select the $15$ largest remaining regions as OCR-Region chunks. For Grid, the main paper reports uniform $3\times3$ page partitioning. We additionally evaluate a finer $5\times5$ partition on Qwen3-VL-Embedding-8B, but its average $\mathrm{NDCG}@10$ drops from $49.41$ with $3\times3$ to $39.24$. The finer grid often breaks semantically continuous content into overly small regions, making it difficult for Qwen3-VL-Embedding-8B to form effective representations.

\paragraph{Embedding Storage and Retrieval}

For a consistent implementation, all precomputed query and document embeddings are kept in the \texttt{bfloat16} (BF16) format and stored in a PKL-based embedding database. Retrieval is performed independently within each ViDoRe v3 subset. For each query, vector-level similarities to all document embeddings in the corresponding subset are computed by direct dot products, after which each method applies its defined page-level aggregation to rank the pages. For ChunkingVDR, the query is compared with every stored page-view embedding, including the full-page and chunk views, and TMR aggregates these similarities into the final estimated page score. The retrieval time reported in the main paper excludes the one-time cost of embedding the document collection. It measures the per-query elapsed time from initiating retrieval, including vector matching and page ranking, through completion of metric evaluation.

\begingroup
\subsection{Training Data and Hard Negative Mining}
\label{sec:training-data}

\paragraph{Data Source and Training Samples}
We randomly sample $50{,}000$ of the $118{,}695$ page-query pairs provided by ColPali \cite{faysse2025colpali} for Adapter training. The collection covers DocVQA, InfographicVQA, TAT-DQA, arXivQA, and pages with synthetic queries from web PDF documents, spanning text, tables, charts, and infographics. Each training instance contains a query, its relevant page, and two mined negative pages, denoted by $(q,d^{+},d^{-}_{1},d^{-}_{2})$. The $2$B and $8$B models use the same training samples. Training uses page-level relevance supervision without additional chunk-level relevance annotations.

\paragraph{Candidate Retrieval}
We use Qwen3-VL-Embedding-8B to encode queries and pages into $4096$-dimensional vectors, apply $\ell_2$ normalization, and retrieve candidates by cosine similarity. For each query-positive pair, the candidate pool contains pages from the same data source as the positive page. Two retrieval paths use query-page similarity and positive-page similarity, respectively. Each path uses $k=10$ and retrieves one extra result to allow removal of the positive page itself. We use the intersection of the two candidate sets when it contains at least two pages, and their union otherwise. Candidates are ranked by the sum of the two similarities, and at most five are retained for scoring.

\paragraph{Candidate Scoring and Selection}
Qwen3-VL-32B-Instruct receives the query, positive page, and candidate page and assigns an integer score from $1$ to $10$ for the candidate's suitability as a hard negative. Decoding uses temperature $0$. The prompt favors candidates with similar layouts, topics, or entities that lack the queried evidence, and assigns low scores to candidates that appear to answer the query. We select the two highest-scoring candidates, breaking ties by the sum of the query-page and positive-page similarities, to form the training tuple.

\paragraph{Prompts}
The boxes provide the vector encoding and hard negative scoring prompts. In the scoring prompt, \texttt{\{query\}} is replaced by the query text. The first input image is the positive page, and the second is the candidate negative page.
\begin{figure}[!t]
\tcbset{
    width=\columnwidth,
    colframe=orange!35,
    colbacktitle=orange!15,
    colback=black!2,
    coltitle=black,
    colupper=black,
    fonttitle=\small\bfseries,
    boxrule=0.6pt,
    arc=2mm,
    left=5pt,right=5pt,top=4pt,bottom=4pt,
    before skip=6pt,after skip=6pt
}
\lstset{basicstyle=\small\rmfamily,columns=fullflexible,numbers=none,xleftmargin=0pt,breaklines=true,breakatwhitespace=true,breakindent=0pt}
\begin{tcolorbox}[title={Prompt for Vector Encoding}]
\begin{lstlisting}
Represent the input for image-text retrieval. Preserve fine-grained document details such as text, tables, chart labels, layout, entities, dates, numbers, and visual style.
\end{lstlisting}
\end{tcolorbox}

\begin{tcolorbox}[title={Prompt for Hard Negative Scoring}]
\begin{lstlisting}
You are mining HARD NEGATIVE pages for document/image retrieval training.

A hard negative should be visually or semantically close to the positive page and plausible for the query, but it must NOT contain the information needed to answer the query.

Score the candidate page from 1 to 10:
1 = irrelevant or clearly from a different topic/type.
3 = somewhat related but easy negative.
5 = related document/image type, but not very confusable.
8 = strong hard negative: similar layout/topic/entities but missing the queried evidence.
10 = excellent hard negative: very confusable with the positive page, yet does not answer the query.

If the candidate appears to answer the query, give 1 or 2 because it may be a false negative.

Query: {query}

The first image is the known positive page. The second image is the candidate negative page.
Respond with ONLY a single integer between 1 and 10.
\end{lstlisting}
\end{tcolorbox}
\end{figure}
\par
\endgroup

\subsection{Reproducibility and Significance}
\paragraph{Baseline Reproducibility}
Table~\ref{tab:reproducibility} shows close agreement between our reproduced baselines and their reported results. The average $\mathrm{NDCG}@10$ differs by only $+0.28$ points for nemotron-colembed-vl-8b-v2 and $-0.01$ points for Qwen3-VL-Embedding-8B. The largest subset-level discrepancy for Nemotron is $0.58$ points on Industrial. These small differences support the fidelity of our baseline reproduction and provide a consistent basis for comparison.

\begin{table*}[t]
    \centering
    \caption{Reproducibility comparison between our reproduced results and reported results. Blank cells indicate unavailable subset-level reported values.}
    \label{tab:reproducibility}
    \resizebox{\textwidth}{!}{
    \begin{tabular}{l l c c c c c c c c c}
        \toprule
        \textbf{Model} & \textbf{Result} & \textbf{CompSci} & \textbf{Energy} & \textbf{FinanceEn} & \textbf{FinanceFr} & \textbf{HR} & \textbf{Industrial} & \textbf{Pharma} & \textbf{Physics} & \textbf{Avg} \\
        \midrule
        nemotron-colembed-vl-8b-v2 & Reproduced & $79.21$ & $70.09$ & $67.24$ & $51.49$ & $66.73$ & $56.61$ & $67.48$ & $50.78$ & $63.70$ \\
        nemotron-colembed-vl-8b-v2 & Reported & $79.30$ & $69.82$ & $67.29$ & $51.54$ & $66.32$ & $56.03$ & $67.19$ & $50.84$ & $63.42$ \\
        \midrule
        Qwen3-VL-Embedding-8B & Reproduced & $76.21$ & $64.80$ & $62.48$ & $45.53$ & $59.60$ & $48.62$ & $66.71$ & $47.95$ & $58.99$ \\
        Qwen3-VL-Embedding-8B & Reported & - & - & - & - & - & - & - & - & $59.00$ \\
        \midrule
        ChunkingVDR-8B & Reproduced & $78.30$ & $67.73$ & $64.10$ & $47.80$ & $62.65$ & $50.84$ & $67.98$ & $49.30$ & $61.09$ \\
        \bottomrule
    \end{tabular}
    }
\end{table*}

\begin{table*}[t]
    \centering
    \caption{Retrieval performance on ViDoRe v2, measured by $\mathrm{NDCG}@5 \times 100$. Avg is the mean over the four subsets. Best results in each column are \textbf{bolded}. $\dagger$ marks subset scores reported by \citet{yan2026beyond}, with averages computed over the listed subsets.}
    \label{tab:vidore-v2}
    \small
\begin{tabular*}{\textwidth}{@{\extracolsep{\fill}}lrrrrr}
\toprule
\textbf{Model} & \textbf{Bio} & \textbf{ESG-M} & \textbf{ESG-human} & \textbf{Econ} & \textbf{Avg} \\
\midrule
Nemotron-ColEmbed-8B-v2 & 66.15 & 60.58 & 72.91 & 60.82 & 65.12 \\
RegionRet-7B & 56.38 & 54.32 & 54.19 & 54.63 & 54.88 \\
Qwen3-VL-Embedding-8B & \textbf{72.07} & 70.65 & 73.88 & 66.46 & 70.77 \\
Qwen3-VL-Embedding-2B & 68.25 & 65.61 & 67.92 & 63.65 & 66.36 \\
Ops-MM-Embed-v1-7B & 54.06 & 55.23 & 66.35 & 60.18 & 58.96 \\
GME-7B$^{\dagger}$ & 53.66 & 54.32 & 65.38 & 54.34 & 56.93 \\
ColParse-7B (GME)$^{\dagger}$ & 62.40 & 57.90 & 68.43 & 59.73 & 62.12 \\
\midrule
\textbf{ChunkingVDR-8B} & 68.72 & \textbf{70.94} & \textbf{76.29} & \textbf{67.58} & \textbf{70.88} \\
\textbf{ChunkingVDR-7B} & 58.04 & 60.49 & 68.46 & 59.61 & 61.65 \\
\textbf{ChunkingVDR-2B} & 66.82 & 68.18 & 67.55 & 65.28 & 66.96 \\
\bottomrule
\end{tabular*}
\end{table*}

\paragraph{Significance of Overall Gains}
We next compare ChunkingVDR-8B with its Qwen3-VL-Embedding-8B backbone using query-level paired differences macro-averaged across subsets (Table~\ref{tab:paired-significance}). The bootstrap $95\%$ confidence interval excludes zero, with a lower bound of $1.82$ $\mathrm{NDCG}@10$ points. The two-sided paired randomization test yields $p=9.999 \times 10^{-5}$, supporting a statistically significant retrieval gain over the base encoder.

\begin{table}[t]
    \centering
    \caption{Query-level paired significance analysis between ChunkingVDR-8B and Qwen3-VL-Embedding-8B on ViDoRe v3. The confidence interval of the improvement is expressed in $\mathrm{NDCG}@10$ points.}
    \label{tab:paired-significance}
    \resizebox{\columnwidth}{!}{
    \begin{tabular}{l c}
        \toprule
        \textbf{Statistic} & \textbf{Value} \\
        \midrule
        Bootstrap $95\%$ CI & $[1.8205, 2.1862]$ \\
        Paired randomization $p$-value, two-sided & $9.999 \times 10^{-5}$ \\
        \bottomrule
    \end{tabular}
    }
\end{table}

\begingroup
\paragraph{Contribution of Adapter Training}
To isolate the contribution of training beyond ACP+TMR, we compare the seed-$42$ trained models with their training-free counterparts. Two-sided paired randomization tests use $100{,}000$ permutations, with Holm correction across the two model-size comparisons. Confidence intervals use $20{,}000$ paired bootstrap resamples within each subset, retaining equal subset weights. Table~\ref{tab:adapter-training-significance} shows gains of $0.33$ and $0.42$ $\mathrm{NDCG}@10$ points for $2$B and $8$B, respectively. Both $95\%$ confidence intervals exclude zero, and both Holm-adjusted $p$-values are $0.000020$. Thus, Adapter training provides a statistically significant additional benefit beyond multi-view aggregation at both model sizes.

\begin{table}[t]
    \centering
    \caption{Query-level paired comparison against training-free ACP+TMR using the seed-$42$ models on ViDoRe v3. Scores and confidence intervals are in $\mathrm{NDCG}@10$ points. Improvements are computed before rounding.}
    \label{tab:adapter-training-significance}
    \resizebox{\columnwidth}{!}{
    \begin{tabular}{l c c}
        \toprule
        \textbf{Statistic} & \textbf{2B} & \textbf{8B} \\
        \midrule
        Training-free ACP+TMR & $55.56$ & $60.66$ \\
        ChunkingVDR & $55.89$ & $61.09$ \\
        Improvement & $+0.33$ & $+0.42$ \\
        Bootstrap $95\%$ CI & $[0.1837,\,0.4845]$ & $[0.2904,\,0.5533]$ \\
        Holm-adjusted $p$-value & $0.000020$ & $0.000020$ \\
        \bottomrule
    \end{tabular}
    }
\end{table}
\par
\endgroup

\paragraph{Training Stability Across Random Seeds}
Finally, across seeds $42$, $43$, and $44$, trained ChunkingVDR-8B achieves an average $\mathrm{NDCG}@10$ of $61.03$, exceeding training-free ACP+TMR by $0.36$ points (Table~\ref{tab:seed-stability}). All three runs improve by $0.32$ to $0.42$ points, while the trained scores vary by only $0.10$ points. The training gain therefore exceeds the observed variation across runs, supporting the stability of the training benefit across the tested seeds.

\begin{table}[t]
    \centering
    \caption{Training stability of ChunkingVDR-8B across random seeds, measured by average $\mathrm{NDCG}@10$ on ViDoRe v3.}
    \label{tab:seed-stability}
    \resizebox{\columnwidth}{!}{
    \begin{tabular}{l c c c c}
        \toprule
        \textbf{Training seed} & \textbf{Seed 42} & \textbf{Seed 43} & \textbf{Seed 44} & \textbf{Avg} \\
        \midrule
        w/o training & $60.66$ & $60.66$ & $60.66$ & $60.66$ \\
        Trained & $61.09$ & $61.00$ & $60.99$ & $61.03$ \\
        \midrule
        Improvement & $+0.42$ & $+0.33$ & $+0.32$ & $+0.36$ \\
        \bottomrule
    \end{tabular}
    }
\end{table}

\subsection{Hyperparameter Selection Strategy}

We set the aggregation temperature $\tau_s$ and contrastive temperature $\tau_c$ to $0.1$, a conventional moderate temperature that avoids overly sharp or flat weighting. The remaining hyperparameters were selected a priori according to qualitative design principles. We use $K=2$ in top-$K$ aggregation to prevent an isolated maximum from dominating the training score without introducing excessive irrelevant evidence. The split sets $L_H=\{2,3,4\}$ and $L_V=\{2,3\}$ provide coarse-to-fine local views while preserving sufficient page context. More horizontal scales capture local evidence along the reading direction, while conservative vertical partitioning reduces excessive fragmentation. These choices were fixed before the final evaluation, and the hyperparameter studies in the main paper further validate the rationale behind these selection principles.

\subsection{Lightweight Residual Alignment Adapter}

We place a shared residual MLP Adapter on top of the frozen query and multi-scale page-view embeddings. Given a base embedding $x\in\mathbb{R}^{d}$, the Adapter applies $\ell_2$ normalization, LayerNorm, two Linear layers, GELU activation, and dropout through the following forward procedure.
\begin{algorithm}[t]
\caption{Forward Pass of the Residual Alignment Adapter}
\label{alg:adapter_forward}
\small
\begin{algorithmic}[1]
\REQUIRE Base embedding $x$, LayerNorm $\mathrm{LN}$, Linear layers $\mathrm{Linear}_1$ and $\mathrm{Linear}_2$, dropout, learnable residual scale $\alpha$
\ENSURE Adapted embedding $z$
\STATE $\bar{x} \leftarrow \operatorname{L2Norm}(x)$
\STATE $u \leftarrow \mathrm{LN}(\bar{x})$
\STATE $u \leftarrow \mathrm{Linear}_1(u)$
\STATE $u \leftarrow \operatorname{GELU}(u)$
\STATE $u \leftarrow \operatorname{Dropout}(u)$
\STATE $r \leftarrow \mathrm{Linear}_2(u)$
\STATE $z \leftarrow \operatorname{L2Norm}(\bar{x}+\alpha r)$
\RETURN $z$
\end{algorithmic}
\end{algorithm}
Both Linear layers include biases, and $\alpha$ is learnable. For the $8$B backbone, $\mathrm{Linear}_1$ maps $4096\rightarrow2048$ and $\mathrm{Linear}_2$ maps $2048\rightarrow4096$. For the $2$B backbone, both Linear layers map $2048\rightarrow2048$. We use dropout probability $0.5$ and initialize $\alpha=0.1$. The weights and bias of $\mathrm{Linear}_2$ are initialized to zero, so the residual branch initially outputs zero and the Adapter acts as an identity transformation on the normalized base embedding. For the $8$B backbone, the Adapter contains $16{,}791{,}553$ trainable parameters, including LayerNorm, both Linear layers, and $\alpha$. The same Adapter is shared by query embeddings and all full-page and chunk-level embeddings, while the vision-language backbone remains frozen.

\begingroup
\subsection{Results on ViDoRe v2}
\label{sec:additional-benchmarks}

We evaluate ChunkingVDR's transferability using the same training data and procedure as in the main experiments, replacing the ViDoRe v3 test set with ViDoRe v2. Table~\ref{tab:vidore-v2} reports $\mathrm{NDCG}@5$ on its four subsets and their arithmetic mean. ChunkingVDR-8B(2B) uses Qwen3-VL-Embedding-8B(2B), and ChunkingVDR-7B uses Ops-MM-Embed-v1-7B.

The $8$B, $7$B, and $2$B variants achieve average scores of $70.88$, $61.65$, and $66.96$, improving their corresponding backbones by $0.11$, $2.69$, and $0.60$ points, respectively. ChunkingVDR-8B achieves the highest average score among the compared models and leads on ESG-M, ESG-human, and Econ. These positive average gains across all three backbones support ChunkingVDR's transferability and show that its retrieval advantage persists on a different benchmark.
\par
\endgroup

\subsection{Pseudocode}

Algorithm~\ref{alg:acp_tmr} summarizes the retrieval-time procedure of ChunkingVDR. ACP first constructs full-page, horizontal-band, and vertical-column views. The Adapter then calibrates their embeddings. TMR performs scale-ordered view selection along the horizontal and vertical routes and uses the better route score as the final page score.

\begin{algorithm*}[t]
\caption{ACP Construction, Adapter Transformation, and TMR}
\label{alg:acp_tmr}
\small
\begin{algorithmic}[1]
\REQUIRE Query $q$, page collection $\mathcal{D}$, image encoder $f_{\mathrm{image}}$, query encoder $f_{\mathrm{text}}$, optional Adapter $A$, residual weight $\alpha$, horizontal splits $L_H$, vertical splits $L_V$
\ENSURE Ranked pages $\mathcal{R}$
\STATE \textbf{Offline ACP indexing:}
\FOR{each page $d \in \mathcal{D}$}
    \STATE $\mathcal{V}_d \leftarrow \{v_{\mathrm{full}}(d)\}$
    \FOR{each split $\ell \in L_H$}
        \STATE Add $\ell$ horizontal-band views $\mathcal{V}^{H,\ell}_d$ to $\mathcal{V}_d$
    \ENDFOR
    \FOR{each split $\ell \in L_V$}
        \STATE Add $\ell$ vertical-column views $\mathcal{V}^{V,\ell}_d$ to $\mathcal{V}_d$
    \ENDFOR
    \FOR{each page view $v_i \in \mathcal{V}_d$}
        \STATE $x_i \leftarrow f_{\mathrm{image}}(v_i)$
        \STATE $z_i \leftarrow \operatorname{norm}(x_i + \alpha A(x_i))$ if Adapter is used, otherwise $z_i \leftarrow \operatorname{norm}(x_i)$
        \STATE Store $z_i$ with its page id, axis type, and split scale
    \ENDFOR
\ENDFOR
\STATE \textbf{Online TMR scoring:}
\STATE $x_q \leftarrow f_{\mathrm{text}}(q)$
\STATE $z_q \leftarrow \operatorname{norm}(x_q + \alpha A(x_q))$ if Adapter is used, otherwise $z_q \leftarrow \operatorname{norm}(x_q)$
\FOR{each page $d \in \mathcal{D}$}
    \STATE $s_{\mathrm{full}} \leftarrow z_q^\top z_{\mathrm{full}}$
    \STATE $P^H \leftarrow \textsc{MultiScaleSelect}(d,H,L_H,z_q)$
    \STATE $P^V \leftarrow \textsc{MultiScaleSelect}(d,V,L_V,z_q)$
    \STATE $\operatorname{RouteScore}(P) \leftarrow \max_{t \in P} z_q^\top z_t + \frac{1}{|P|}\sum_{t \in P} z_q^\top z_t + s_{\mathrm{full}}$
    \STATE $S_d \leftarrow \max(\operatorname{RouteScore}(P^H), \operatorname{RouteScore}(P^V))$
\ENDFOR
\STATE \textbf{return} pages sorted by $S_d$ in descending order
\STATE
\STATE \textbf{Procedure} $\textsc{MultiScaleSelect}(d,A,L_A,z_q)$
\STATE $P \leftarrow [v_{\mathrm{full}}(d)]$
\FOR{$k=1$ to $|L_A|$}
    \STATE $\ell_k \leftarrow$ the $k$-th split scale in $L_A$
    \STATE $C_k \leftarrow \mathcal{V}^{A,\ell_k}_d$
    \STATE $t_k \leftarrow \arg\max_{u \in C_k} z_q^\top z_u$
    \STATE Append $t_k$ to $P$
\ENDFOR
\STATE \textbf{return} $P$
\end{algorithmic}
\end{algorithm*}

Algorithm~\ref{alg:adapter_training} gives the training procedure for the residual Adapter. The base embedding model is frozen, and only the Adapter is optimized by contrasting the positive page against negative pages with the temperature-scaled top-$K$ aggregation score defined in the main paper.

\begin{algorithm*}[t]
\caption{Residual Adapter Training with Multi-Node Contrastive Learning}
\label{alg:adapter_training}
\small
\begin{algorithmic}[1]
\REQUIRE Training tuples $\{(q,D^+,D^-_1,\ldots,D^-_m)\}$, frozen base encoders $f_{\mathrm{text}}$ and $f_{\mathrm{image}}$, Adapter $A$, splits $L_H,L_V$, residual weight $\alpha$, top-$K$ value $K$, aggregation temperature $\tau_s$, contrastive temperature $\tau_c$
\ENSURE Trained Adapter $A$
\FOR{each training epoch}
    \FOR{each mini-batch $\mathcal{B}$}
        \STATE $\mathcal{L}_{\mathcal{B}} \leftarrow 0$
        \FOR{each tuple $(q,D^+,D^-_1,\ldots,D^-_m) \in \mathcal{B}$}
            \STATE Build local ACP chunk-view sets $\mathcal{V}_{D^+},\mathcal{V}_{D^-_1},\ldots,\mathcal{V}_{D^-_m}$ using $L_H$ and $L_V$, excluding full-page views
            \STATE $x_q \leftarrow f_{\mathrm{text}}(q)$; $z_q \leftarrow \operatorname{norm}(x_q+\alpha A(x_q))$
            \FOR{each page set $D \in \{D^+,D^-_1,\ldots,D^-_m\}$}
                \FOR{each view $v_i \in \mathcal{V}_{D}$}
                    \STATE $x_i \leftarrow f_{\mathrm{image}}(v_i)$; $z_i \leftarrow \operatorname{norm}(x_i+\alpha A(x_i))$
                    \STATE $a_i \leftarrow z_q^\top z_i$
                \ENDFOR
                \STATE $\mathcal{T}_K \leftarrow \operatorname{TopK}_{K}(\{a_i\})$
                \STATE $S(q,D) \leftarrow \tau_s \log\left(\frac{1}{K}\sum_{a\in\mathcal{T}_K}\exp(a/\tau_s)\right)$
            \ENDFOR
            \STATE $\mathcal{L} \leftarrow -\log \frac{\exp(S(q,D^+)/\tau_c)}{\exp(S(q,D^+)/\tau_c)+\sum_{j=1}^{m}\exp(S(q,D^-_j)/\tau_c)}$
            \STATE $\mathcal{L}_{\mathcal{B}} \leftarrow \mathcal{L}_{\mathcal{B}}+\mathcal{L}$
        \ENDFOR
        \STATE Update Adapter parameters using $\mathcal{L}_{\mathcal{B}}/|\mathcal{B}|$; keep $f_{\mathrm{text}}$ and $f_{\mathrm{image}}$ frozen
    \ENDFOR
\ENDFOR
\STATE \textbf{return} $A$
\end{algorithmic}
\end{algorithm*}

\end{document}